\documentclass[lettersize,journal]{IEEEtran}
\usepackage{graphicx}
\usepackage{array}
\usepackage{amsmath,amsfonts,amssymb}
\usepackage[ruled,vlined,linesnumbered]{algorithm2e}
\usepackage{xcolor}
\usepackage[justification=raggedright,singlelinecheck=false,font=small,skip=2pt]{caption}
\usepackage{balance}
\usepackage{epstopdf}
\usepackage{etoolbox}
\usepackage[caption=false,font=normalsize,labelfont=rm,textfont=rm]{subfig}
\usepackage{textcomp}
\usepackage{stfloats}
\usepackage{url}
\usepackage{verbatim}
\usepackage{cite}
\usepackage[colorlinks]{hyperref}
\hypersetup{citecolor=blue}

\newcounter{constr}
\renewcommand{\theconstr}{\theequation\alph{constr}}

\newcommand{\startconstr}{%
	\refstepcounter{equation}%
	\setcounter{constr}{0}%
}

\newcommand{\constrtag}{%
	\refstepcounter{constr}%
	\tag{\theconstr}%
}

\makeatletter
\newskip\bibfix@skip
\newif\ifbibfix@target
\let\bibfix@orighskip\hskip

\begin{document}
\bstctlcite{IEEEexample:BSTcontrol}
\title{ Early Smoke Detection via Laser Link under Restricted Precision}

\author{Tao Zhang, Yang Chen, Lizhong Yang, Huibing Yang, Yaxing Wei, Zhongquan Yuan
	\vspace{-9mm}
	\thanks{This work was supported by Science and Technology Projects of State Grid Anhui Electric Power Co., Ltd(52120523001C) and Anhui Provincial Natural Science Foundation(2208085UD13).(Corresponding author: Tao Zhang)}
	\thanks{L. Yang is with State Key Laboratory of Fire Science,
		University of Science and Technology of China, Hefei, Anhui, 230026, P.R.China (email: yanglz@ustc.edu.cn).}
	\thanks{T. Zhang, H. Yang, Y. Wei and Z. Yuan are with State Key Laboratory of Fire Science, University of Science and Technology of China, Hefei, Anhui 230026, China, and also with Hefei  Intelligent Transportation Investment and Operation Co., Ltd., Hefei, Anhui 230051, China (e-mail: zhangtao523@mail.ustc.edu.cn, 117914472@qq.com, 296593878@qq.com, 13956994191@163.com)}
	\thanks{Y. Chen is with the National Mobile Communications Research Laboratory, Southeast University, Nanjing, 210096, China.(e-mail: q2460846608@163.com).}	
}


\maketitle

\begin{abstract}
	This letter proposes a single-bit sliding-window detector for early smoke warning in hardware-constrained underground utility tunnels. The received optical intensity is modeled under lognormal scintillation and quantized into a binary indicator by comparison with a physical threshold, eliminating the need to store or process full-precision observations. The quantization threshold and sliding-window parameters (window length and decision count) are jointly optimized to maximize detection probability under an explicit false-alarm constraint and a memory-imposed window-length limit. To avoid exhaustive mixed-integer search, the binomial-tail design is relaxed through the regularized incomplete Beta function into a smooth continuous program, solved offline via sequential quadratic programming, and recovered to feasible integer parameters by nearest-neighbor rounding. The resulting online detector requires only a single comparator, a short circular buffer, and an integer counter. Simulations and field experiments over a free-space laser link confirm strict false-alarm control and shorter average alarm delay than the Mann--Kendall and sequential probability ratio test benchmarks under stringent memory constraints.
\end{abstract}



\section{Introduction}

\IEEEPARstart{U}{nderground} utility tunnels are critical urban infrastructure
vulnerable to cable-fire hazards, where co-located cables, sustained electrical
loads, and restricted ventilation create high fire risks~\cite{fire8040154,LIU2026107439}. Because cable
fires typically begin with smoldering before progressing to open combustion,
smoke sensing provides a crucial early-warning advantage over infrared thermal
detection~\cite{zou2025empowering}. In practice, continuous monitoring over
dense, extended tunnel networks imposes strict constraints on node cost,
memory, and computation, motivating a reliable smoke detector that operates
under highly restricted sensing precision.

Existing approaches address tunnel fire monitoring from different angles, yet
each faces limitations under dense-deployment constraints \cite{dense1,dense3,dense2}.
Image- and video-based methods exploit visual smoke features but are hampered
by poor illumination, structural occlusion, and prohibitive edge-computing
overhead~\cite{11331882,electronics14091809}.
IoT fire-monitoring architectures support distributed sensing, yet most rely on
continuous multi-bit measurements whose resource consumption grows unfavorably
with deployment density~\cite{safety11020041}.
Optical smoke sensing is inherently suited to early warning, but many reported
schemes require multi-channel receivers, precise calibration, or specialized
hardware, raising per-node cost~\cite{kim2025led,
	photonics12040362}.
Classical sequential and nonparametric detectors, notably the sequential
probability ratio test~(SPRT) and Mann--Kendall~(MK) test, serve as important
benchmarks but are designed for full-precision observations and do not target
single-bit sequential detection under explicit false-alarm
constraints~\cite{Wald1948,basseville1993detection,fa1,kendall1975rank,fa2}.
Although single-bit sensing has demonstrated strong potential in low-cost
inference and distributed detection~\cite{11426752,11143965,amp1,amp2,amp3,inference},
its principled application to sequential smoke detection for tunnel
nodes, balancing earliest-detection latency with formal false-alarm
guarantees, remains unexplored.

This letter proposes a single-bit sliding-window smoke detector tailored for
hardware-constrained utility tunnel nodes. The main contributions are threefold.
\begin{IEEEenumerate}
	\item A single-bit quantized laser-link smoke detection framework is proposed,
	in which each received optical-intensity sample is encoded as a binary
	indicator by comparison with a physical threshold, eliminating the need to
	store or process full-precision observations.
	\item The quantization threshold and sliding-window parameters are jointly
	optimized under a prescribed false-alarm-rate constraint, yielding an
	analytically tractable design suitable for resource-limited sensing nodes.
	\item Simulation and field experiments validate that the proposed method
	achieves reliable false-alarm control and shorter alarm delay than the SPRT
	and MK benchmarks under severe memory constraints.
\end{IEEEenumerate}

\begin{figure}[t!]
	\centering
	\includegraphics[width=\columnwidth]{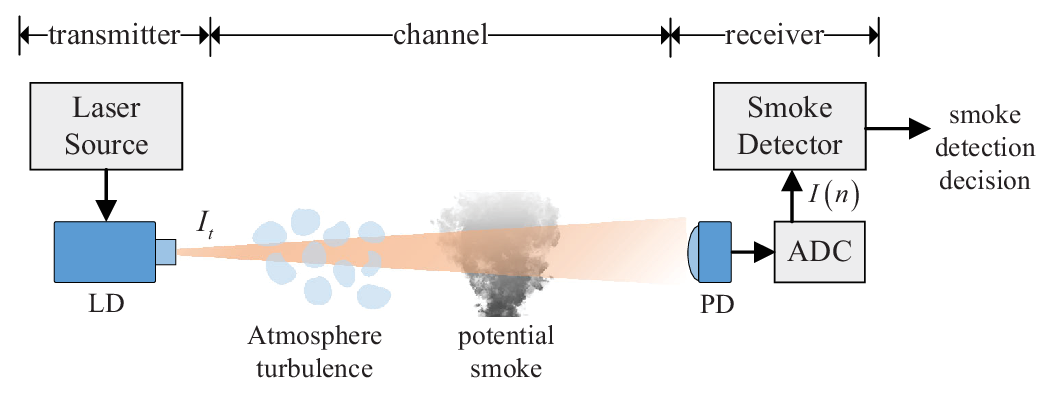}
	\caption{System model of the proposed laser-based smoke detection system.}
	\label{fig: system model}
\end{figure}
\section{Proposed Quantized Optimization Problem}\label{sec.2}

As illustrated in Fig.~\ref{fig: system model}, the considered system consists of a laser transmitter and a receiver separated by a free-space optical path of length $L$ inside a utility tunnel. The transmitter emits a constant optical intensity, and the receiver samples the received intensity sequence $\{I(n)\}$ at a rate $f_s$. In the absence of smoke, the received signal fluctuates due to atmospheric scintillation; when smoke enters the propagation path, the signal experiences additional attenuation. The objective is to detect this attenuation as early as possible under low-complexity hardware constraints.

Under the smoke-free hypothesis $\mathcal{H}_0$, the received intensity is modeled as
\begin{align}
	\mathcal{H}_0:~ I(n) = I_0\, e^{x(n)},
\end{align}
where $I_0$ is the nominal received intensity, and $\{x(n)\}$ are i.i.d. Gaussian random variables with $x(n)\sim\mathcal{N}(\mu_x,\sigma_x^2)$. The random term $x(n)$ represents the log-domain fluctuation of the received intensity, mainly capturing atmospheric scintillation and other small-scale multiplicative channel perturbations. Therefore, $e^{x(n)}$ follows a lognormal distribution, and so does $I(n)$. With the unit-mean normalization $\mathrm{E}\{e^{x(n)}\}=1$, the Gaussian mean is set to $\mu_x=-\sigma_x^2/2$.

Under the smoke-present hypothesis $\mathcal{H}_1$, smoke introduces an additional attenuation factor:
\begin{align}
	\mathcal{H}_1:~ I(n) = I_0\, e^{x(n)}\, e^{\xi},
\end{align}
where $\xi < 0$ is a nominal smoke attenuation parameter that specifies the target detection sensitivity. The quantity $e^{\xi}$ serves as an equivalent attenuation level for detector design, without requiring a detailed particle-scale smoke model.

To enable low-cost implementation, each received sample is quantized into one bit by comparing against a threshold $\gamma$:
\begin{align}
	q(n) = \mathbf{1}\{I(n) \leq \gamma\},
\end{align}\label{qn}
where $\mathbf{1}\{\cdot\}$ is the indicator function. Define the one-bit exceedance probabilities under each hypothesis as
\begin{align}
	p_0(\gamma) &\triangleq \Pr\!\left(q(n)=1 \mid \mathcal{H}_0\right), \\
	p_1(\gamma,\xi) &\triangleq \Pr\!\left(q(n)=1 \mid \mathcal{H}_1\right).
\end{align}
Since smoke reduces the received intensity, $p_1(\gamma,\xi) > p_0(\gamma)$ for any $\xi < 0$.

The proposed detector operates on a sliding window of length $N$. Let
\begin{align}
	S_N(n) = \sum_{i=n-N+1}^{n}q(i)
\end{align}
denote the count of low-intensity events in the current window. The smoke-alarm decision variable at time $n$ is defined as
\begin{align}
	\delta_n=\mathbf{1}\{S_N(n) \geq K\},
\end{align}
where $K$ is the decision threshold. The detector is thus fully specified by the parameter tuple $(K,N,\gamma)$. $\delta_n=1$ indicates that a smoke alarm is declared, and $\delta_n=0$ otherwise. 

Let $P_{FA} = \Pr(\delta_n=1 \mid \mathcal{H}_0)$ and $P_D = \Pr(\delta_n=1 \mid \mathcal{H}_1)$ denote the false-alarm and detection probabilities, respectively. The design goal is to maximize $P_D$ subject to
\begin{align}
	P_{FA} \leq \epsilon, ~ N \leq M,
\end{align}
where $\epsilon$ is the prescribed false-alarm upper bound and $M$ is the maximum allowable window length imposed by memory constraints. The optimization problem is formulated as:
\begin{align}
	\textbf{Problem (P1a):}~ \max_{K, N, \gamma} ~ & P_D, \label{eq:p1a_obj}\\
	\startconstr
	\text{s.t.} ~ & P_{FA} \le \epsilon, \constrtag \label{eq:p1a_pfa}\\
	& 1 \le K \le N \le M. \constrtag \label{eq:p1a_knm}
\end{align}

The average alarm delay is evaluated in Section~\ref{sec.6} as a key practical performance metric rather than imposed here as an explicit design constraint.

\section{Proposed Single-Bit Sliding-Window Detector}\label{sec.3}
\subsection{Benchmarks: Solution via Existing Methods}\label{sec.4}

To provide reproducible benchmarks, we summarize two full-precision detectors used for comparison, namely the Mann--Kendall (MK) test~\cite{Mann1945,kendall1975rank} and the sequential probability ratio test (SPRT)~\cite{Wald1947}. Both methods operate on high-resolution multi-bit quantized received-intensity samples and are evaluated under the same maximum window length $M$.

For the MK test, define the log-normalized samples in an
\(N\)-sample window as
\begin{equation}
	y_i(n)=\ln\frac{I(n-N+i)}{I_0},
	~ i=1,\ldots,N .
\end{equation}
The MK statistic is
\begin{equation}
	S_n=
	\sum_{i=1}^{N-1}\sum_{j=i+1}^{N}
	\operatorname{sgn}\!\left(y_j(n)-y_i(n)\right).
\end{equation}

\(S_n\) follows an exact finite-sample permutation
distribution without ties. Let \(C_N=\binom{N}{2}\) and
\(\mathcal{S}_N=\{-C_N,-C_N+2,\ldots,C_N\}\).
If \(A_N(r)\) denotes the coefficient of \(q^r\) in
$
	\prod_{\ell=1}^{N}
	\left(1+q+\cdots+q^{\ell-1}\right),
$
the exact lower-tail probability is
\begin{equation}
\Pr\!\left\{S_n\le -C_N+2r \mid \mathcal{H}_0\right\}
	=
	\frac{1}{N!}\sum_{k=0}^{r}A_N(k).
\end{equation}
	Let $F_N(-C_N+2r)=\Pr\!\left\{S_n\le -C_N+2r \mid \mathcal{H}_0\right\}$, we therefore select
the closest attainable threshold as
\begin{equation}
	s_{\alpha_s}(N)
	=
	\underset{s\in\mathcal{S}_N}{\arg\min}\,
	\left|F_N(s)-\alpha_s\right|.
\end{equation}
Since smoke produces a downward intensity trend, the one-sided MK
decision rule is
\begin{equation}
	\delta_n^{\mathrm{MK}}
	=
	\mathbf{1}\!\left\{S_n\le s_{\alpha_s}(N)\right\},
\end{equation}
where $\delta_n^{\mathrm{MK}}=1$ indicates an MK alarm, $\delta_n^{\mathrm{MK}}=0$ otherwise.

For the SPRT, the log-intensity observation $y(n)=\ln(I(n)/I_0)$ satisfies
$y(n)\sim\mathcal{N}(\mu_j,\sigma_x^2)$ under $\mathcal{H}_j$, $j\in\{0,1\}$,
where $\mu_0=-\sigma_x^2/2$ and $\mu_1=\mu_0+\xi$. Let
\begin{align}
	f_j(y)=\frac{1}{\sqrt{2\pi\sigma_x^2}}
	\exp\!\left[-\frac{(y-\mu_j)^2}{2\sigma_x^2}\right],
	~ j\in\{0,1\},
\end{align}
denote the corresponding Gaussian density. The finite-window log-likelihood statistic is then defined as
\begin{align}
	\Lambda_N(n)=\sum_{i=n-N+1}^{n}\ln\frac{f_1(y(i))}{f_0(y(i))}.
\end{align}

For the one-sided finite-window implementation, define
$\kappa=\xi^2/\sigma_x^2$. Under $\mathcal{H}_0$, the
single-sample log-likelihood ratio follows
$\mathcal{N}(-\kappa/2,\kappa)$, and hence
$\Lambda_N(n)\mid\mathcal{H}_0
\sim\mathcal{N}(-N\kappa/2,N\kappa)$.
For a prescribed per-window false-alarm probability $\epsilon$, the
upper alarm threshold is calibrated as
\begin{equation}
	h_N=
	-\frac{N\kappa}{2}
	+\sqrt{N\kappa}\,
	\Phi^{-1}(1-\epsilon),
\end{equation}
such that
$
	\Pr\!\left\{
	\Lambda_N(n)\ge h_N
	\mid\mathcal{H}_0
	\right\}
	=\epsilon.
$
The corresponding decision rule is
\begin{equation}
	\delta_n^{\mathrm{SPRT}}
	=
	\mathbf{1}\!\left\{
	\Lambda_N(n)\ge h_N
	\right\},
\end{equation}
where $\delta_n^{\mathrm{SPRT}}=1$ indicates an SPRT alarm,
$\delta_n^{\mathrm{SPRT}}=0$ otherwise.

\subsection{Proposed Single-Bit Sliding-Window Detector}\label{sec.5}

\begin{algorithm}[t!]
	\caption{Optimal Parameter Design via SQP}
	\label{alg:sqp_opt}
	\KwIn{Scintillation parameters $\xi, \sigma_x$, false-alarm bound $\epsilon$, maximum window length $M$}
	\KwOut{Optimal parameters $(K^* ,N^* , a^*)$}
	Initialize $\boldsymbol {w}^{(0)}$, multipliers $\lambda^{(0)}, \boldsymbol{\mu}^{(0)}$, and Hessian $\mathbf{H}^{(0)}$\;
	\While{KKT conditions not satisfied}{
		Compute gradient $\nabla F(\boldsymbol {w}^{(k)})$, $\nabla h(\boldsymbol {w}^{(k)})$, $\{\nabla g_i(\boldsymbol {w}^{(k)})\}_{i=1}^{3}$\;
		Compute Hessian $\nabla_{\boldsymbol {w}}^2\mathcal L$\;
		Solve QP (P3) for $\boldsymbol {d}^{(k)}$, $\lambda_{\mathrm{QP}}^{(k)}$, $\boldsymbol{\mu}_{\mathrm{QP}}^{(k)}$\;
		
		Line-search for step size $\varsigma^{(k)}$; update $\boldsymbol {w}^{(k+1)}\leftarrow\boldsymbol {w}^{(k)}+\varsigma^{(k)}\boldsymbol {d}^{(k)}$\;
		Update multipliers $\lambda_w^{(k+1)}\leftarrow\lambda_{\mathrm{QP}}^{(k)}$, $\boldsymbol{\mu}^{(k+1)}\leftarrow\boldsymbol{\mu}_{\mathrm{QP}}^{(k)}$\;
	}
	Record continuous optimum $\tilde{\boldsymbol {w}}=[\tilde{K},\tilde{N},\tilde{p}_0]^T$\;
	Form discrete candidate set $\mathcal{C}$ using~\eqref{eq:candidate_set}\;
	\For{each $(K_c,N_c)\in\mathcal C$}{
		Recover $p_{0}$ by solving $I_{p_{0}}(K_c,N_c-K_c+1)=\epsilon$\;
		Evaluate $P_{D} \leftarrow I_{\psi(p_0)}(K_c,N_c-K_c+1)$\;
	}
	$(K^*,N^*) \leftarrow \arg\max_{(K_c,N_c)\in\mathcal C} P_{D}$\;
	Recover $a^* \leftarrow -\sigma_x^2/2+\sigma_x\Phi^{-1}(p_0^*)$\;
	\textbf{return} $(K^* ,N^* , a^*)$\;
\end{algorithm}

Traditional detectors such as MK and SPRT rely on full-precision continuous sampling, leading to high ADC cost and memory overhead that are unsuitable for underground utility tunnel sensor networks. To address this issue, we propose a lightweight sliding-window detector based entirely on single-bit quantized observations: each received optical-intensity sample $I(n)$ is compared with the physical threshold $\gamma=I_0e^a$ and encoded according to \eqref{qn}. Based on the lognormal scintillation model in Section~\ref{sec.2}, the single-sample false-alarm and detection probabilities are given by:
\begin{equation}
	p_0 = \Phi\!\left(\frac{a+\sigma_x^2/2}{\sigma_x}\right),~
	p_1 = \Phi\!\left(\frac{a-\xi+\sigma_x^2/2}{\sigma_x}\right),
\end{equation}
where $\Phi(\cdot)$ is the standard normal cumulative distribution function (CDF). Eliminating $a$ yields $p_1$ as a monotone function of $p_0$:
\begin{equation}
	p_1 = \psi(p_0) = \Phi\!\left(\Phi^{-1}(p_0)-\frac{\xi}{\sigma_x}\right).\label{eq:p1_p0}
\end{equation}

Thus, for fixed $\xi$ and $\sigma_x$, $\gamma$, $p_0$, and $p_1$ provide equivalent parameterizations of the same design degree of freedom, so the optimization over $\gamma$ can be reformulated as an optimization over $p_0$.

Define the binomial-tail probability $B(K,N,p)=\sum_{j=K}^{N}\binom{N}{j}p^j(1-p)^{N-j}$. The system-level false-alarm and detection probabilities are
\begin{equation}
	P_{FA}=B(K,N,p_0), ~ P_D=B(K,N,p_1).
\end{equation}

Since $B(K,N,p)$ is increasing in $p$ and $\psi$ is also increasing, the false-alarm constraint is active at the optimum, i.e., $B(K,N,p_0)=\epsilon$. Consequently, (P1a) is simplified to:
\begin{align}
	\textbf{Problem (P1b):}~ \max_{K, N, p_0} ~ & B(K, N, \psi(p_0)) \label{eq:p1b_obj}\\
	\startconstr
	\text{s.t.}~ & B(K, N, p_0)=\epsilon, \constrtag \label{eq:p1b_bkn}\\
	& 1 \le K \le N \le M. \constrtag \label{eq:p1b_knm}
\end{align}

\begin{algorithm}[t!]
	\caption{Online Single-Bit Quantized Detection}
	\label{alg:swsb_detect}
	\KwIn{Optimal parameters $(K^* ,N^* , a^*)$, incoming $I(n)$}
	\KwOut{Alarm trigger events}
	Initialize circular buffer $\mathbf{q}\leftarrow\emptyset$, counter $S_N(0) \leftarrow 0$\;
	Set threshold $\gamma^* \leftarrow I_0 e^{a^*}$\;
	\For{each incoming sample $I(n)$}{
		$q_{\mathrm{new}} \leftarrow \mathbf{1}\{I(n) \leq \gamma^*\}$\;
		Append $q_{\mathrm{new}}$ to $\mathbf{q}$ and update $S_N(n) \leftarrow S_N(n-1)+q_{\mathrm{new}}$\;
		\If{$|\mathbf{q}| > N^*$}{
			$q_{\mathrm{old}} \leftarrow \text{pop oldest from } \mathbf{q}$\;
			$S_N(n) \leftarrow S_N(n)-q_{\mathrm{old}}$\;
		}
		\If{$|\mathbf{q}| = N^*$ and $S_N(n) \ge K^*$}{
			\textbf{Trigger Smoke Alarm}\;
		}
	}
\end{algorithm}

Directly solving the mixed-integer Problem (P1b) by exhaustive search incurs an $\mathcal{O}(M^2)$ complexity. To enable scalable gradient-based optimization, we use the regularized incomplete Beta representation $B(K,N,p)=I_p(K,N-K+1)$, relax $K$ and $N$ to continuous variables, and define $\boldsymbol {w}=[K,N,p_0]^T$, yielding the following nonlinear programming (NLP) problem:
\begin{align}
	\textbf{Problem (P2):} ~ \min_{\boldsymbol {w}}~ & F(\boldsymbol {w}) = -I_{\psi(p_0)}(K,N-K+1) \label{eq:p2r_obj}\\
	\startconstr
	\text{s.t.}~ & h(\boldsymbol {w}) = I_{p_0}(K,N-K+1)-\epsilon =0, \constrtag \label{eq:p2r_h}\\
	& g_1(\boldsymbol {w})=1-K\le 0, \constrtag \label{eq:p2r_g1}\\
	& g_2(\boldsymbol {w})=K-N\le 0, \constrtag \label{eq:p2r_g2}\\
	& g_3(\boldsymbol {w})=N-M\le 0. \constrtag \label{eq:p2r_g3}
\end{align}

\begin{figure*}[t!]
	\centering\subfloat[False alarm rate under $\mathcal{H}_0$.]
	{\includegraphics[width=0.33\textwidth]{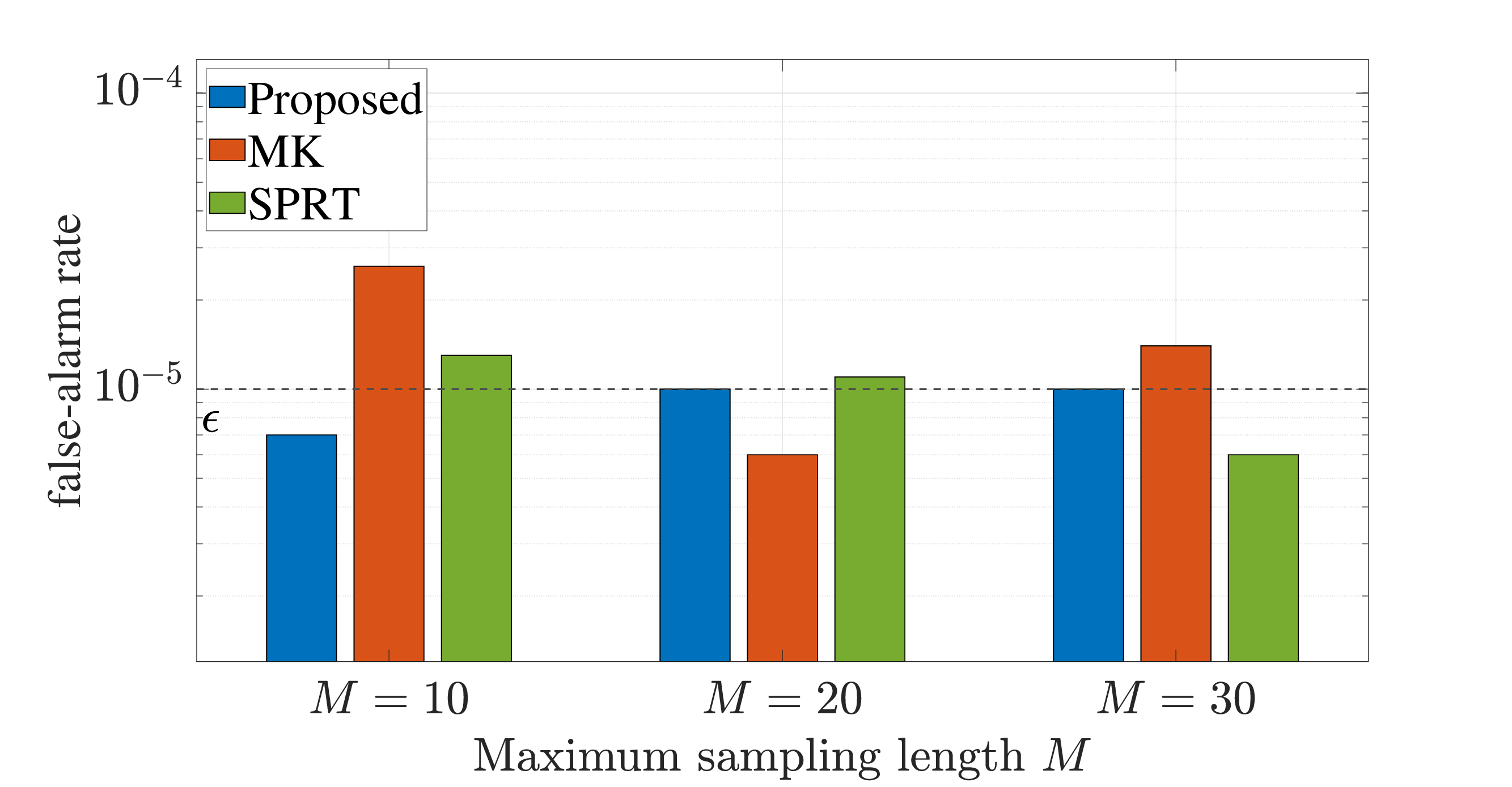}\label{fig:sim_fa}}
	\hfil\subfloat[Detection probability after smoke onset.]
	{\includegraphics[width=0.33\textwidth]{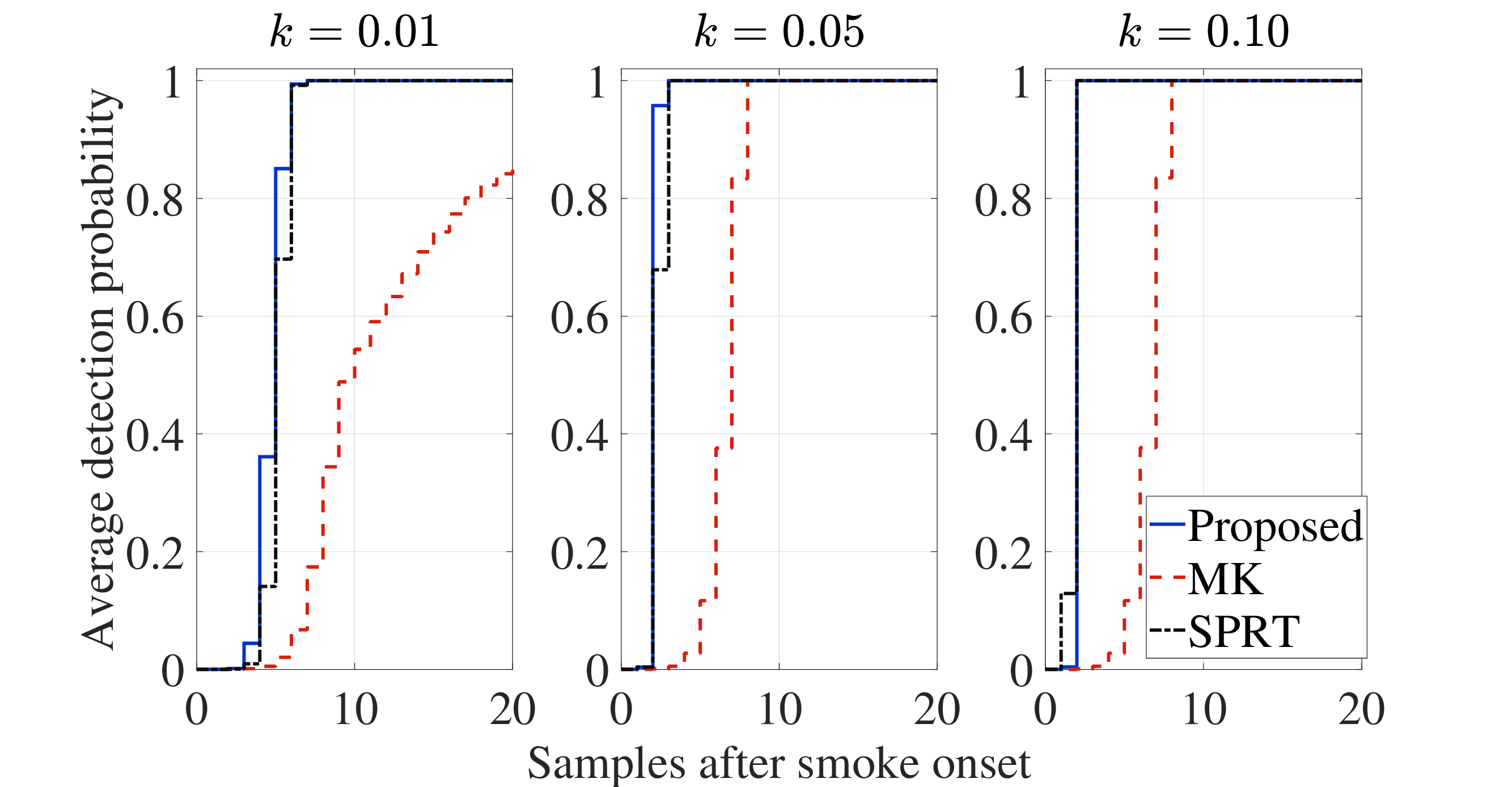}\label{fig:sim_pd}}
	\hfil\subfloat[Average alarm delay at $e^{\xi}=0.3$.]
	{\includegraphics[width=0.33\textwidth]{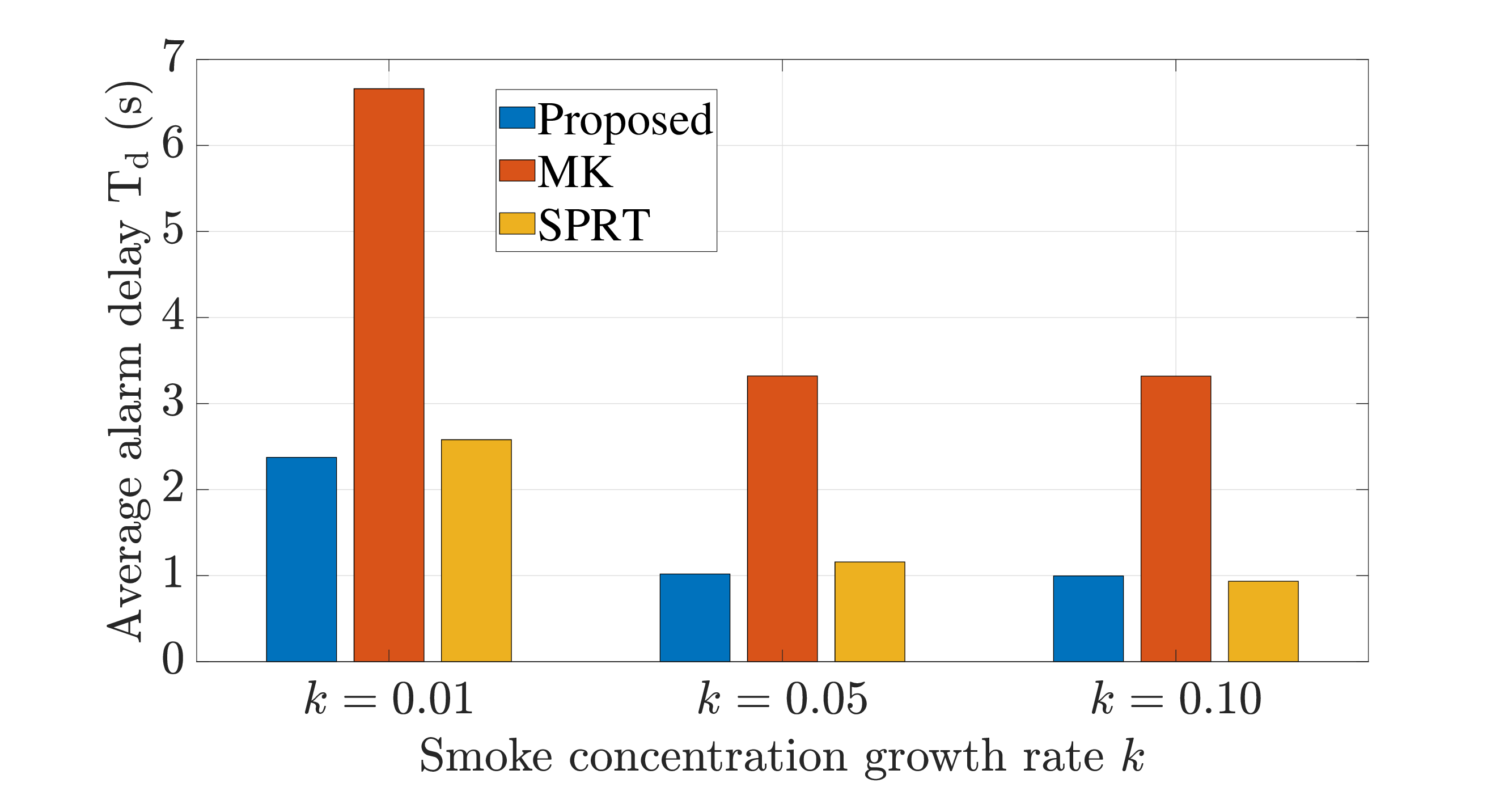}\label{fig:sim_delay}}
	\caption{Simulation results: false-alarm control, detection probability, and alarm delay of the proposed detector compared with MK and SPRT.}
	\label{fig:sim_results}
		\vspace{-8mm}
\end{figure*}

\begin{figure*}[t!]
	\centering\subfloat[Empirical false alarm rate.]
	{\includegraphics[width=0.32\textwidth]{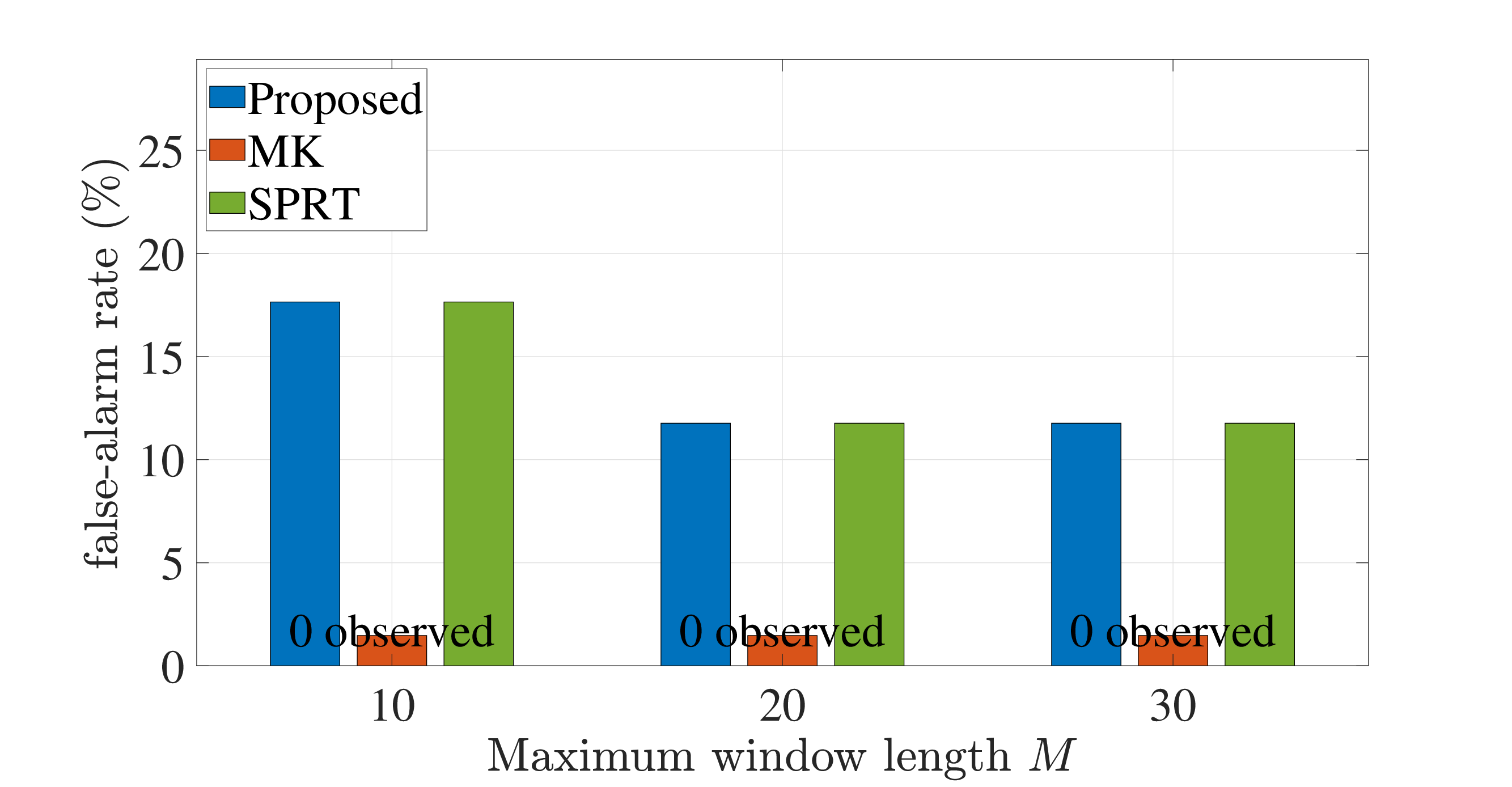}\label{fig:exp_fa}}
	\hfil\subfloat[Measured detection probability at $e^{\xi}=0.3$ and $M=10$.]
	{\includegraphics[width=0.32\textwidth]{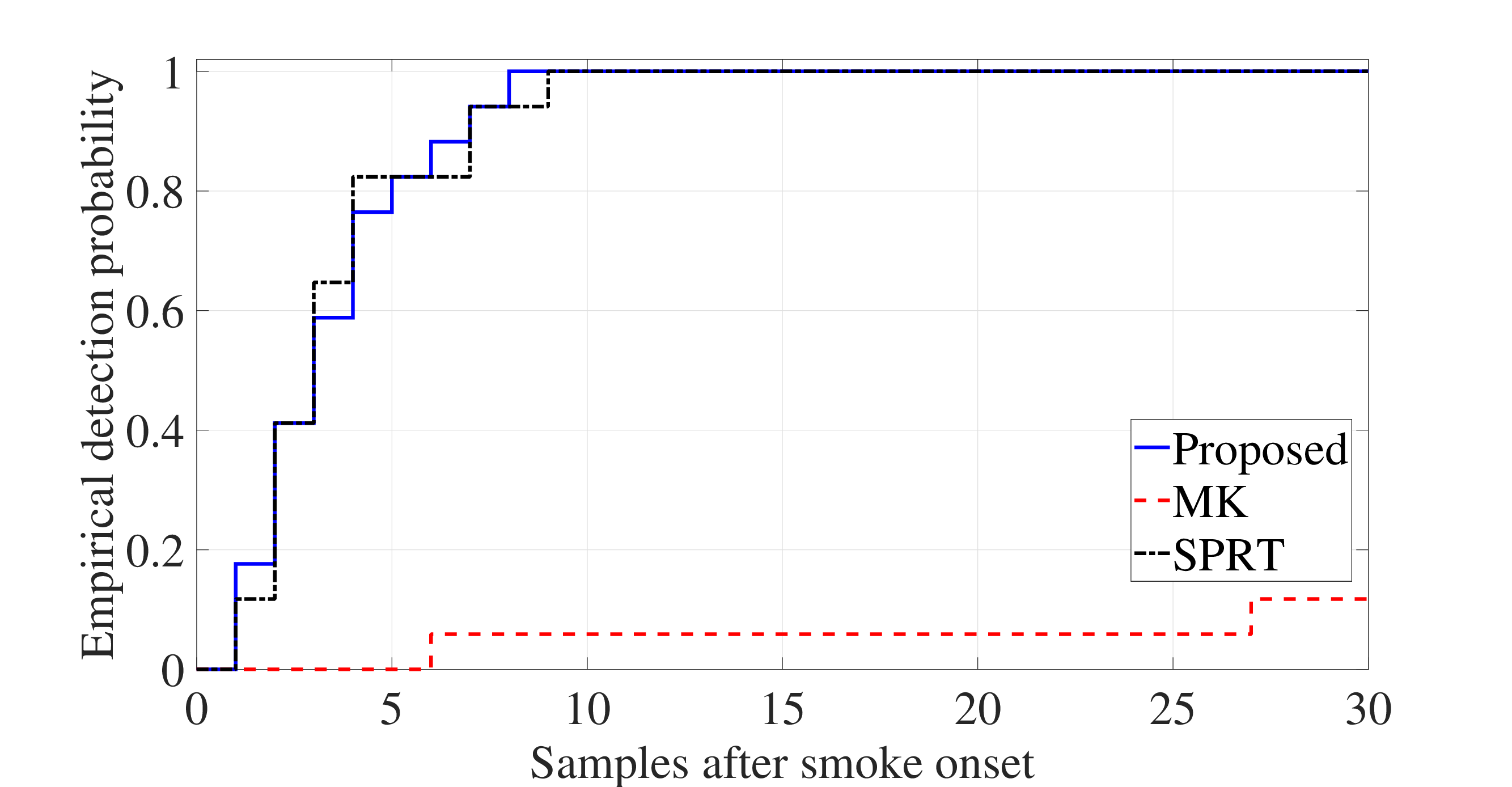}\label{fig:exp_pd}}
	\hfil\subfloat[Measured average alarm delay under different attenuation settings.]
	{\includegraphics[width=0.32\textwidth]{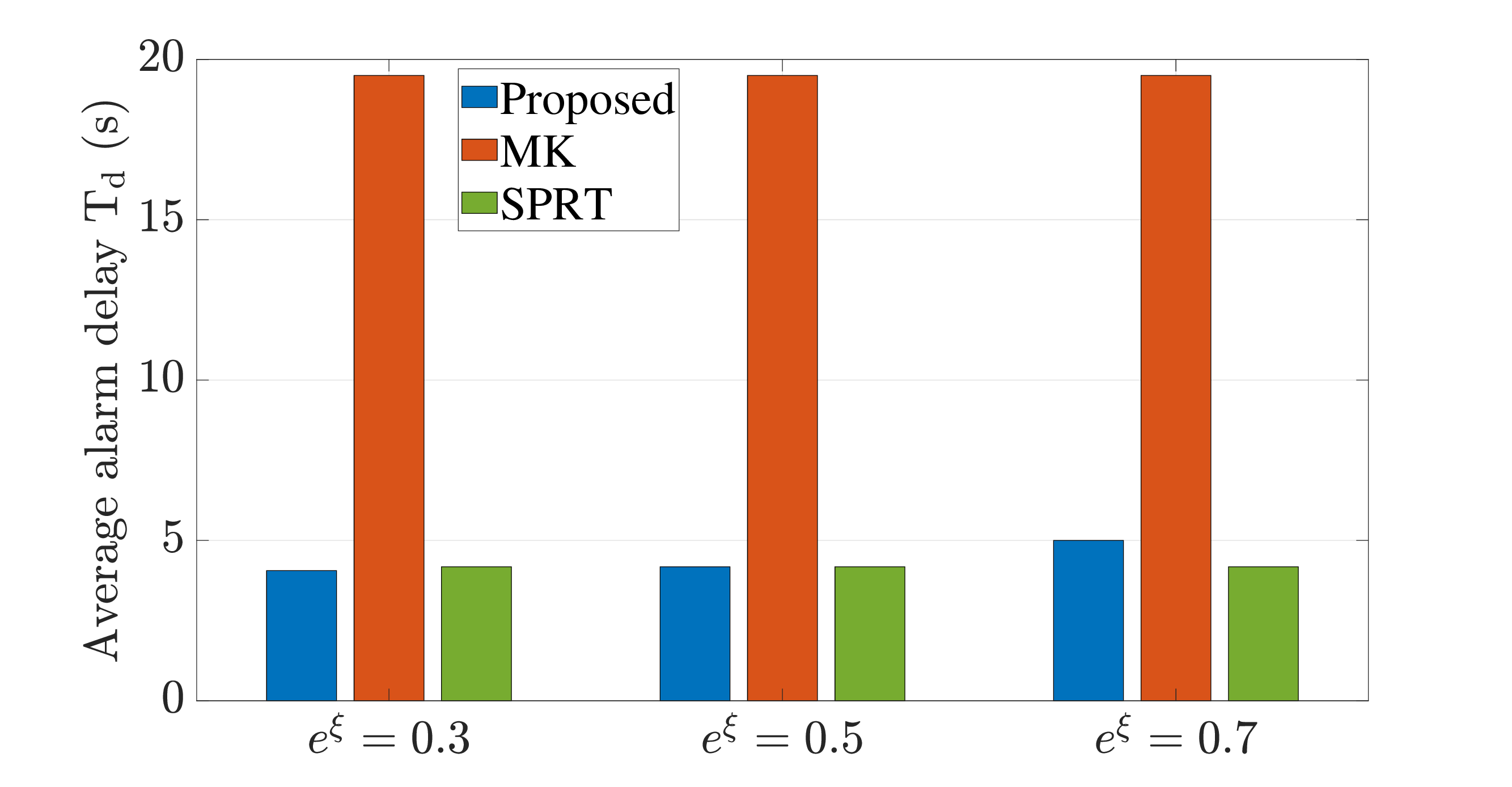}\label{fig:exp_delay}}
	\caption{Experimental results from 17 set of independent field trials (300 tested points in one set): empirical false-alarm rate, post-onset detection probability, and average alarm delay.}
	\label{fig:exp_results}
\end{figure*}

Problem (P2) is efficiently solved using sequential quadratic programming (SQP) \cite{Nocedal2006}. The Lagrangian is constructed as:
\begin{equation}
	\mathcal L(\boldsymbol w,\lambda_w,\boldsymbol\mu) = F(\boldsymbol {w}) +\lambda_w h(\boldsymbol {w}) +\sum_{i=1}^{3}\mu_i g_i(\boldsymbol {w}). \label{eq:l_lagrangian}
\end{equation}
where $\lambda_w$ is the Lagrange multiplier associated with the equality constraint $h(\boldsymbol {w})=0$, and $\boldsymbol{\mu}=[\mu_1,\mu_2,\mu_3]^T$ collects the multipliers associated with the inequality constraints $g_i(\boldsymbol {w})\leq 0$, $i\in\{1,2,3\}$. 

At iteration $k$, with the current point $\boldsymbol {w}^{(k)}$, the objective and constraints are approximated via Taylor expansions to find the search direction $\boldsymbol {d}$:
\begin{align}
	F(\boldsymbol {w}^{(k)}+\boldsymbol {d}) &\approx F(\boldsymbol {w}^{(k)}) + \nabla F(\boldsymbol {w}^{(k)})^T\boldsymbol {d} + \frac{1}{2}\boldsymbol {d}^T \mathbf H^{(k)} \boldsymbol {d}, \label{eq:sqp_taylor_obj}\\
	h(\boldsymbol {w}^{(k)}+\boldsymbol {d}) &\approx h(\boldsymbol {w}^{(k)}) + \nabla h(\boldsymbol {w}^{(k)})^T\boldsymbol {d} = 0, \label{eq:sqp_linear_h}\\
	g_i(\boldsymbol {w}^{(k)}+\boldsymbol {d}) &\approx g_i(\boldsymbol {w}^{(k)}) + \nabla g_i(\boldsymbol {w}^{(k)})^T\boldsymbol {d} \le 0, i\in\{1,2,3\}, \label{eq:sqp_linear_g}
\end{align}
where $\mathbf H^{(k)}$ represents the Hessian matrix $\nabla_{\boldsymbol {w}}^2\mathcal L$. This formulates the QP subproblem:
\begin{align}
	\textbf{Problem (P3):} ~ \min_{\boldsymbol {d}}~ & \nabla F(\boldsymbol {w}^{(k)})^T\boldsymbol {d} + \frac{1}{2}\boldsymbol {d}^T \mathbf H^{(k)} \boldsymbol {d} \label{eq:p3_obj}\\
	\startconstr
	\text{s.t.}~ & h(\boldsymbol {w}^{(k)}) + \nabla h(\boldsymbol {w}^{(k)})^T\boldsymbol {d} =0, \constrtag \label{eq:p3_h}\\
	& g_i(\boldsymbol {w}^{(k)}) + \nabla g_i(\boldsymbol {w}^{(k)})^T\boldsymbol {d} \le 0. \constrtag \label{eq:p3_g}
\end{align}
where the last constraint holds for $i\in\{1,2,3\}$.

Solving (P3) yields the step direction $\boldsymbol {d}^{(k)}$ alongside the quadratic programming (QP) multipliers $\lambda_{\mathrm{QP}}^{(k)}$ and $\boldsymbol\mu_{\mathrm{QP}}^{(k)}$, which update $\lambda_w^{(k+1)}$ and $\boldsymbol\mu^{(k+1)}$. The variables are then updated via line search with step size $\varsigma^{(k)}$:
\begin{equation}
	\boldsymbol {w}^{(k+1)} = \boldsymbol {w}^{(k)} + \varsigma^{(k)}\boldsymbol {d}^{(k)}. \label{eq:sqp_update}
\end{equation}

Upon KKT convergence to the continuous optimum $\tilde{\boldsymbol {w}} = [\tilde{K},\tilde{N},\tilde{p}_0]^T$, integer recovery is performed over the nearest-neighbor set:
\begin{equation}
	\mathcal C = \left\{(\lfloor\tilde{K}\rfloor,\lfloor\tilde{N}\rfloor),(\lceil\tilde{K}\rceil,\lfloor\tilde{N}\rfloor),(\lfloor\tilde{K}\rfloor,\lceil\tilde{N}\rceil),(\lceil\tilde{K}\rceil,\lceil\tilde{N}\rceil)\right\}. \label{eq:candidate_set}
\end{equation}
where $\lfloor\cdot\rfloor$ and $\lceil\cdot\rceil$ denote the floor and ceiling operators, respectively.

For each $(K_c,N_c)\in\mathcal C$, we recompute $p_0$ based on the exact false alarm boundary:
\begin{equation}
	I_{p_0}(K_c,N_c-K_c+1)=\epsilon, \label{eq:p0_recovery}
\end{equation}
and evaluate the exact detection probability:
\begin{equation}
	p_1=\psi(p_0),~P_D=I_{p_1}(K_c,N_c-K_c+1). \label{eq:pd_recovery}
\end{equation}
The pair maximizing $P_D$ is selected as the discrete optimum $(K^*,N^*)$, with its recovered single-sample probability denoted as $p_0^*$. The final threshold is given by:
\begin{equation}
	a^* = \mu_x+\sigma_x\Phi^{-1}(p_0^*). \label{eq:optimal_a}
\end{equation}

The above optimization runs entirely offline. Online detection requires only one hardware comparator set to $I_0e^{a^*}$, one circular buffer of length $N^*$, and an integer counter: an alarm is triggered whenever the running sum of binary samples reaches $K^*$, imposing negligible hardware and computational overhead. 

Algorithms \ref{alg:sqp_opt} and \ref{alg:swsb_detect} summarize the complete workflow. Algorithm \ref{alg:sqp_opt} defines the offline parameter design utilizing the proposed relaxation-SQP-rounding framework, while Algorithm \ref{alg:swsb_detect} implements the real-time online detection using purely single-bit operations and $\mathcal{O}(1)$ integer summation, ensuring ultra-low computational overhead.

\section{Numerical and Experimental Results}\label{sec.6}

In this section, we evaluate the proposed single-bit detector against the MK and SPRT benchmarks described in Section~\ref{sec.4}. Unless otherwise stated, simulations use an optical path length $L=100$\,m, wavelength $\lambda=650$\,nm, sampling rate $f_s=2$\,Hz, false-alarm limit $\epsilon=10^{-5}$, and memory depths $M\in\{10,20,30\}$. Smoke attenuation after onset follows a logistic growth profile, with rates $k\in\{0.01,0.05,0.10\}$ representing slow, medium, and fast smoke buildups. These parameters are adopted in this study and may be adjusted for practical engineering requirements. For benchmark configuration, both detectors are calibrated to the same prescribed per-window false-alarm probability
$\epsilon=10^{-5}$. The proposed detector uses the optimized parameters $(K^*,N^*,a^*)$ obtained from the offline design in Section~\ref{sec.5}. 

Experimental validation uses 17 independent field trials (each
containing at least 300 samples) over a
$10$\,m free-space link with a $650$\,nm laser and smoke cake.
Pre-smoke data establish baseline intensity and lognormal statistics
for parameter optimization without using post-onset information.

\paragraph{False-Alarm Performance}

In $10^6$ Monte Carlo trials under $\mathcal{H}_0$
(Fig.~\ref{fig:sim_results}\subref{fig:sim_fa}), the proposed
detector satisfies the false-alarm constraint $\epsilon$ for all
tested $M$, whereas MK and SPRT violate it in some cases. Field
results (Fig.~\ref{fig:exp_results}\subref{fig:exp_fa}) show similar
false-alarm behavior for the proposed detector and SPRT, while MK
produces no false alarms. This discrepancy indicates sensitivity of
model-based detectors to deviations between outdoor baseline
statistics and the calibration model. The field results should be
interpreted cautiously because only 17 trials are available.

\paragraph{Detection Probability and Alarm Delay}

Post-onset performance is evaluated at $M=10$ and $e^{\xi}=0.3$.
Simulations show similarly rapid responses for the proposed detector
and SPRT, whereas MK requires substantially more samples, especially
under slow smoke growth (Fig.~\ref{fig:sim_results}\subref{fig:sim_pd}).
Across growth rates, the proposed detector achieves delays comparable
to SPRT and much shorter than MK
(Fig.~\ref{fig:sim_results}\subref{fig:sim_delay}).

Field results show the same trend: the proposed detector and SPRT
yield nearly identical detection curves and comparable delays across
$\xi$, whereas MK detects few trials and has much longer delays
(Fig.~\ref{fig:exp_results}\subref{fig:exp_pd} and
\subref{fig:exp_delay}).

\section{Conclusions}\label{sec.7}
This letter presents a single-bit sliding-window detector for early smoke detection in memory-limited free-space optical systems. Optimized under false-alarm and window constraints, it matches SPRT detection performance and substantially outperforms MK in simulations and field tests.

\balance
\bibliographystyle{IEEEtran}
\bibliography{yinyong}

\end{document}